\documentclass[11pt]{article}
\usepackage[T1]{fontenc}
\usepackage{lmodern}
\usepackage{amsmath,amssymb,amsthm,mathtools}
\usepackage[a4paper,margin=27mm]{geometry}
\usepackage{booktabs,microtype,caption}
\usepackage[hidelinks]{hyperref}
\hypersetup{pdftitle={Binary distance-five codes via affine-fiber extensions of quadratic APN graphs},pdfsubject={Explicit binary [85,72,5] and [283,266,5] codes}}
\newcommand{\F}{\mathbb F_2}

\newcommand{\im}{\operatorname{im}}
\newcommand{\rk}{\operatorname{rank}}
\newcommand{\Ker}{\operatorname{ker}}
\newtheorem{theorem}{Theorem}
\newtheorem{proposition}[theorem]{Proposition}
\newtheorem{lemma}[theorem]{Lemma}
\newtheorem{corollary}[theorem]{Corollary}
\title{Binary distance-five codes via affine-fiber extensions\\ of quadratic APN graphs}
\author{
  Vladislav Grauman\thanks{Corresponding author. Email: vladislav.grauman@math.msu.ru} \and Ivan Sobolev\thanks{Email: sobolev.ivan@physics.msu.ru}
}
\date{}
\begin{document}
\maketitle
\begin{abstract}
We construct binary linear codes of minimum distance at least five by extending punctured graphs of almost perfect nonlinear (APN) functions in a parity-check space of one additional dimension. Building on Chen's two-block construction, we formulate an exact extension criterion in terms of derivative images. For quadratic APN functions, cross-fiber compatibility is characterized by a binary linear system and associated direction subspaces determined, up to a change of variables, by the ortho-derivative. When the fiber labels form a Sidon set, the remaining condition reduces to a packing problem for within-fiber pair-sum supports, independent of the choice of compatible affine representatives. For arbitrary labels we identify the additional conditions. We obtain explicit binary linear $[85,72,5]_2$ and $[283,266,5]_2$ codes, exceeding the cited reference lengths at redundancies $13$ and $17$ by four and five, respectively. Both codes have covering radius three and are quasi-perfect. Their overall parity extensions, as well as those of the shortenings retaining the core and at least one new column, are optimal with respect to minimum distance. For the seven occupied labels of the length-85 construction, we establish the exact maximum extension size of $22$. Complete construction data and independent verification programs are provided.
\end{abstract}



\section{Introduction}\label{sec:introduction}

Binary linear codes of minimum distance at least five correct any pattern of at most two errors. An enduring problem is to construct such codes with as little redundancy as possible at a fixed length, or to maximize their length at a fixed redundancy. A classical example is the primitive binary double-error-correcting Bose--Chaudhuri--Hocquenghem (BCH) code \cite{Hocquenghem1959,BoseRayChaudhuri1960}, which has length $2^m-1$ and redundancy $2m$ for $m\ge3$.  Improvements at a prescribed redundancy may require constructions that are not immediately visible from the usual cyclic-code description.

There is a natural additive-combinatorial formulation of this problem. Regard the columns of a binary parity-check matrix as elements of an elementary abelian $2$-group. The corresponding code has minimum distance at least five if and only if the columns are nonzero and pairwise distinct and their set is both sum-free and Sidon. In particular, no four distinct columns may sum to zero. The term \emph{Sidon set} comes from additive number theory and harmonic analysis \cite{Sidon1932}. In elementary abelian $2$-groups, the definition uses the distinct-pair convention recalled below. The correspondence with double-error-correcting linear codes, together with bounds and small-dimensional classifications, has been studied systematically by Czerwinski and Pott \cite{CzerwinskiPott2024}, see also Nagy \cite{Nagy2025}. Thus the construction of binary codes with few parity checks may be approached as a problem of finding large sum-free Sidon subsets of binary vector spaces.

A particularly useful source of Sidon sets comes from \emph{almost perfect nonlinear} (APN) functions.  APN functions arose in the study of resistance to differential cryptanalysis \cite{Nyberg1994}, while their relationships with error-correcting codes were developed, among other places, by Carlet, Charpin, and Zinoviev \cite{CarletCharpinZinoviev1998}. For a function $F\colon\F^m\to\F^m$, the APN property is equivalent to the Sidon property of its graph in $\F^{2m}$.  In particular, the classical choice $F(x)=x^3$ over $\mathbb F_{2^m}$ gives a parity-check representation of the primitive binary $2$-error-correcting BCH code after the origin is removed from the graph.  Other APN functions, including examples obtained by switching or related modifications, allow one to replace this classical core by sets with different algebraic and combinatorial structure \cite{EdelPott2009}.

A direct predecessor is Chen's construction of distance-five codes \cite{Chen1991}. He introduced the two-block parity-check matrix with one additional check coordinate and stated the corresponding column-sum criterion. His primitive BCH core is the punctured graph of the Gold function $F(x)=x^3$. His $[79,66,5]_2$ example retains its $63$ columns and adds $16$ columns with four repeated labels, giving four fibers of size four in the terminology used here \cite[Section~IV]{Chen1991}. Batten, Davidson, and Storme \cite{BattenDavidsonStorme2000} analyzed Chen's inverted construction $Y_1$, establishing restrictions on the fields for which that particular construction succeeds. The present work instead allows arbitrary quadratic APN cores and studies their fiber compatibility and packing conditions.

The question of how APN graphs sit inside larger Sidon sets has itself attracted attention.  Carlet studied maximality of APN graphs under inclusion \cite{Carlet2022}.  More recently, Czerwinski and Pott obtained large Sidon sets, and hence new binary distance-five codes, by taking suitable hyperplane sections of APN graphs with favorable Walsh spectra \cite{CzerwinskiPott2026}. Unlike the hyperplane-section approach, which selects points from an APN graph in a smaller ambient space, the present construction retains the entire graph with the origin removed as a core in one coordinate hyperplane and adds columns in its complementary coset.

More precisely, let $F\colon V\to V$ be APN, where $V=\F^m$ and $F(0)=0$. We retain the core
\[
 \widehat B_F=\{(0,x,F(x)):x\in V\setminus\{0\}\}
       \subseteq\F\oplus V\oplus V
\]
and seek additional columns $(1,y,z)$ with $(y,z)\in Q\subseteq V\oplus V$ that preserve minimum distance at least five. The extension criterion (Theorem~\ref{thm:extension}) reformulates Chen's column-sum criterion \cite[Theorem~1]{Chen1991} in terms of derivative images for arbitrary APN cores.

Our main structural contributions concern the quadratic case. First, Theorem~\ref{thm:affine-fibers} characterizes compatibility between nonempty fibers with prescribed first coordinates (labels) by a binary linear system and associated direction subspaces. The system can be rewritten using only the ortho-derivative of $F$ (Lemma~\ref{lem:basepoint-shift}). Second, when the labels form a Sidon set, Theorem~\ref{thm:packing} reduces the remaining Sidon condition to a disjoint packing of within-fiber pair-sum supports. In particular, once compatibility is established, the maximum extension size depends only on the direction subspaces, not on the compatible affine representatives. This removes the need to search over affine representatives for fixed Sidon labels. For arbitrary labels, Proposition~\ref{prop:general-labels} identifies the additional cross-fiber conditions. The APN graph correspondence, derivative hyperplanes, and pair-sum distance test are standard ingredients; the contribution is their combination into these exact structural reductions and explicit code constructions.

The explicit examples add $22$ points to a $63$-column core and $28$ points to a $255$-column core, giving $[85,72,5]_2$ and $[283,266,5]_2$ codes. Table~\ref{tab:comparison} places their sizes beside the cited reference sizes. The Sidon sets obtained by adjoining zero have one more point than the corresponding code lengths.

\begin{center}
\begin{minipage}{\linewidth}
\centering\small
\captionof{table}{Comparison with cited reference sizes.
Each size pair is Sidon-set size / code length.}\label{tab:comparison}
\begin{tabular}{@{}rllr@{}}
\toprule
Redundancy & Cited reference size & This paper & Gain\\
\midrule
$13$ & $82\,/\,81$ \cite[Table~2]{CzerwinskiPott2026}
     & $86\,/\,85$ & $4$\\
$17$ & $279\,/\,278$ \cite[Theorem~5.6]{Thornburgh2025}
     & $284\,/\,283$ & $5$\\
\bottomrule
\end{tabular}
\end{minipage}
\end{center}

The comparisons in Table~\ref{tab:comparison} establish improvements over the specified reference sizes, not global maximality of code length at either redundancy. By contrast, the overall parity extensions give $[86,72,6]_2$ and $[284,266,6]_2$ codes that are optimal with respect to minimum distance at their respective lengths and dimensions, as are the parity extensions of the shortening families in Section~\ref{sec:comparisons} (Corollary~\ref{cor:distance-six}). Both distance-five codes have covering radius three (Proposition~\ref{prop:covering}) and hence are quasi-perfect double-error-correcting codes. Section~\ref{sec:comparisons} also compares the length-85 construction and its parity extension with the corresponding entries in Grassl's online code tables.

We first recall the coding-theoretic and APN preliminaries.  We then characterize admissible extensions by derivative avoidance, specialize the criterion to quadratic APN functions, and develop the compatible fiber construction and its Sidon packing formulation. We describe an exact search procedure, give two explicit instances and their coding-theoretic consequences, and present a certificate-verification procedure independent of the discovery search.

\section{Preliminaries}\label{sec:preliminaries}

Throughout, $V=\F^m$, and addition in $V$ is written $+$ (or, when coordinates are fixed, bitwise XOR).  We fix a nondegenerate symmetric bilinear pairing $\langle\cdot,\cdot\rangle$ on $V$, thereby identifying $V$ with its dual. The arguments require only nondegeneracy. For a linear map $L$, we write $\Ker L$ and $\im L$ for its kernel and image.  When convenient we also identify $V$ with the additive group of $\mathbb F_{2^m}$. This identification does not affect any of the additive conditions below.

\subsection{Binary linear codes and Sidon sets}\label{subsec:sidon-codes}

Let $H$ be an $r\times n$ binary matrix of row rank $r$, with columns $h_1,\dots,h_n\in\F^r$.  Its kernel
\[
 C(H)=\{c\in\F^n:Hc^{\mathsf T}=0\}
\]
is an $[n,n-r,d]_2$ linear code, where $d$ is the smallest number of columns of $H$ whose sum is zero.  In particular, $d\ge5$ if and only if no nonempty selection of at most four columns sums to zero.

A subset $S$ of an elementary abelian $2$-group $G$ is called a \emph{Sidon set} if the sums $a+b$ are distinct as $\{a,b\}$ ranges over unordered pairs of \emph{distinct} elements of $S$.  Equivalently, $a+b+c+d\ne0$ whenever $a,b,c,d\in S$ are pairwise distinct.  We call $S$ \emph{sum-free} if $(S+S)\cap S=\varnothing$, where $S+S=\{a+b:a,b\in S\}$. If $0\notin S$, this is equivalent to $a+b+c\ne0$ for all pairwise distinct $a,b,c\in S$. The distinct-pair convention in the Sidon definition is essential in characteristic two, since $a+a=0$ for every $a\in G$.

Thus the columns of $H$ define a code of minimum distance at least five if and only if they are distinct nonzero elements and their set is both sum-free and Sidon.  This is the form of the code--Sidon correspondence that we use \cite{CzerwinskiPott2024}.  The Sidon condition alone gives the elementary counting bound
\begin{equation}\label{eq:elementary-sidon-bound}
  \binom{|S|}{2}\le |G|-1;
\end{equation}
indeed, all sums of distinct pairs are different nonzero group elements.  We shall use the same bound for subsets of affine subspaces: translating a set does not change its pairwise sums in characteristic two, so only the dimension of the underlying vector space matters.

\subsection{APN functions and the graph construction}\label{subsec:apn-core}

For $F\colon V\to V$ and $s\in V$, define its derivative in direction $s$ by
\[
  D_sF(x)=F(x+s)+F(x).
\]
The function $F$ is \emph{almost perfect nonlinear} (APN) if, for every $s\ne0$ and every $t\in V$, the equation $D_sF(x)=t$ has at most two solutions.  Since $D_sF(x+s)=D_sF(x)$, all nonempty fibers of $D_sF$ then have exactly two points, and $|\im D_sF|=2^{m-1}$.  Replacing $F$ by $F+F(0)$ has no effect on this property, so we assume from now on that $F(0)=0$.

The graph
\[
 \mathcal G_F=\{(x,F(x)):x\in V\}\subseteq V\oplus V
\]
is Sidon if and only if $F$ is APN.  Indeed, equality between the sums of two distinct graph-point pairs is exactly the occurrence of four distinct arguments giving the same nontrivial derivative value. Because $(0,0)\in\mathcal G_F$, the graph with the origin removed (which we call the \emph{punctured graph})
\begin{equation}\label{eq:apn-punctured-graph}
 B_F=\mathcal G_F\setminus\{(0,0)\}
   =\{(x,F(x)):x\in V\setminus\{0\}\}
\end{equation}
is not only Sidon but also sum-free: a zero sum of three distinct points of $B_F$ would give a zero sum of four distinct points of $\mathcal G_F$.  Consequently the columns $B_F$ define a code of length $2^m-1$ and minimum distance at least five. Its redundancy is $\dim\operatorname{span}B_F$.

For a familiar example, identify $V$ with $\mathbb F_{2^m}$ and take $F(x)=x^3$, a Gold APN function.  Then $B_F$ is the standard parity-check column set $(x,x^3)$ for the primitive binary $2$-error-correcting BCH code (after choosing binary bases for the two field coordinates).  The wider class of APN functions thus offers alternatives to this BCH-type core, retaining the crucial additive property but changing the geometry of derivative images \cite{CarletCharpinZinoviev1998,Carlet2022}.

\subsection{Quadratic APN functions and derivative hyperplanes}
\label{subsec:quadratic-derivatives}

We call $F$ \emph{quadratic} if its coordinate functions have algebraic degree at most two.  For such an $F$ with $F(0)=0$, the polarization
\begin{equation}\label{eq:polarization}
  L_s(x)=F(x+s)+F(x)+F(s)
\end{equation}
is linear in $x$ for each $s\in V$.  If $F$ is also APN and $s\ne0$, then $\Ker L_s=\{0,s\}$ and $\operatorname{rank}(L_s)=m-1$. Therefore $\im L_s$ is a hyperplane.  There is a unique nonzero $n_s\in V$ such that
\[
 \im L_s=\{t\in V:\langle n_s,t\rangle=0\}.
\]
The map $\pi_F\colon V\to V$ defined by $\pi_F(0)=0$ and $\pi_F(s)=n_s$ for $s\ne0$ is the \emph{ortho-derivative} of $F$ with respect to the chosen pairing \cite[Definition~2]{BeierleLeanderPerrin2022}. We retain the notation $n_s$ for its nonzero-direction values. Setting $c_s=\langle n_s,F(s)\rangle\in\F$, we obtain
\begin{equation}\label{eq:derivative-hyperplane}
 \im D_sF=F(s)+\im L_s
   =\{t\in V:\langle n_s,t\rangle=c_s\}.
\end{equation}
Thus, for quadratic APN functions, a condition that a vector $w\in V$ \emph{avoid} a derivative image is equivalent to the single binary linear equation
\begin{equation}\label{eq:avoidance-equation}
  w\notin\im D_sF
  \quad\Longleftrightarrow\quad
  \langle n_s,w\rangle=1+c_s\qquad(s\ne0).
\end{equation}
This elementary observation is the source of the linear constraints underlying our construction.

\subsection{The two-block extension problem}\label{subsec:two-block}

We work in $\F\oplus V\oplus V$ and place the punctured APN graph in the first coordinate hyperplane:
\begin{equation}\label{eq:extended-apn-core}
  \widehat B_F=\{(0,x,F(x)):x\in V\setminus\{0\}\}.
\end{equation}
For an auxiliary set $Q\subseteq V\oplus V$ define
\begin{equation}\label{eq:two-block-columns}
 \mathcal H(F,Q)=\widehat B_F\cup
           \{(1,y,z):(y,z)\in Q\}.
\end{equation}
This is Chen's two-block construction \cite[equation~(1)]{Chen1991}, with the punctured graph of an arbitrary normalized APN function as its core. The core columns by themselves have no dependencies of weight at most four.  The problem is to determine which sets $Q$ may be adjoined without creating any such dependence.  As the new columns have first coordinate one, every possible zero sum must contain an even number of them.  In particular, the genuinely mixed obstructions have exactly two new columns and can be described using the derivatives of $F$.  The exact criterion will be given in the next section.

For the later specialization, we write the auxiliary set as a union of fibers
\begin{equation}\label{eq:fiber-decomposition}
 Q=\bigcup_{a=0}^{K-1}\bigl(\{y_a\}\times Z_a\bigr),
 \qquad y_a\in V\text{ distinct},\quad
       \varnothing\ne Z_a\subseteq V.
\end{equation}
The vector $y_a$ will be called the \emph{fiber label} and the subset $Z_a$ its \emph{fiber}.  A common translation of all points of $Q$ leaves pairwise sums unchanged, so, when useful, we may normalize one label to $y_0=0$.  The structural results below show how quadratic APN derivatives restrict the possible fibers to compatible affine spaces and how the remaining Sidon requirement can be imposed combinatorially. The selected fiber itself need not be an affine subspace.

\section{The extension criterion}\label{sec:extension-criterion}

We first work with an arbitrary APN function $F\colon V\to V$ satisfying $F(0)=0$. Quadraticity is not needed until the next section. For $s\ne0$ put $I_s=\im D_sF$. The criterion below is a derivative-image formulation of Chen's column-sum criterion \cite[Theorem~1]{Chen1991}. For the Gold core $F(x)=x^3$ and his specified form of the added columns, Chen also gave an equivalent field-trace condition \cite[Theorem~3]{Chen1991}. An equivalent additive-combinatorial viewpoint is to adjoin zero to the column set and consider
\[
 \mathcal H(F,Q)\cup\{0\}
 = (\{0\}\times\mathcal G_F)\cup(\{1\}\times Q).
\]
Since the columns are distinct and nonzero, minimum distance at least five is equivalent to the Sidon property of this set. A mixed zero sum of four distinct points consists of two points from each block. The pair sums of the full graph are precisely $(s,t)$ with $s\ne0$ and $t\in I_s$. In the original column set, the graph pair involving the origin corresponds to a three-column obstruction. The other graph pairs correspond to four-column obstructions. The following lemma makes this distinction explicit.

\begin{lemma}\label{lem:core-sums}
In this lemma and its proof, we suppress the leading zero coordinate of the core columns and work with $B_F\subseteq V\oplus V$. For every $s\ne0$, the elements with first coordinate $s$ that can be written as one core column or as a sum of two distinct core columns are exactly
\[
 \{(s,t):t\in I_s\}.
\]
More precisely, the single core column is $(s,F(s))$, and the sums of two distinct core columns with first-coordinate sum $s$ are exactly $\{(s,t):t\in I_s\setminus\{F(s)\}\}$. Neither type of representation has first coordinate zero.
\end{lemma}
\begin{proof}
A pair of graph points whose arguments sum to $s$ has the form $(x,F(x))$, $(x+s,F(x+s))$, with sum $(s,D_sF(x))$. The derivative value $F(s)$ is attained at $x=0,s$. The APN property implies that these are its only preimages. Thus this value disappears from the two-column sums when the origin is deleted, but it is precisely the remaining single column $(s,F(s))$. Every other derivative value has its two preimages outside $\{0,s\}$ and supplies a pair of distinct core columns. Finally, distinct arguments cannot sum to zero, and all core arguments are nonzero.
\end{proof}

\begin{theorem}[Exact extension criterion]\label{thm:extension}
Let $Q\subseteq V\oplus V$. The column set $\mathcal H(F,Q)$ in \eqref{eq:two-block-columns} has no dependence involving at most four columns if and only if both of the following conditions hold:
\begin{enumerate}
\item $Q$ is Sidon;
\item for every two distinct points $(y,z),(y',z')\in Q$ with $s=y+y'\ne0$, one has
\begin{equation}\label{eq:derivative-avoidance}
 z+z'\notin I_s.
\end{equation}
\end{enumerate}
Its columns are automatically distinct and nonzero. If its binary rank is $r$, its kernel has parameters
\[
 [\,2^m-1+|Q|,\;2^m-1+|Q|-r,\;\ge5\,]_2.
\]
\end{theorem}
\begin{proof}
The core columns are distinct nonzero vectors and have no dependence of weight at most four by Section~\ref{subsec:apn-core}. Every new column has leading coordinate one, so is nonzero and differs from every core column. Distinct points of $Q$ give distinct new columns.

A zero sum contains an even number of new columns. With no new columns, the core property applies. With four new columns, the dependence is exactly a sum of four distinct points of $Q$ equal to zero, excluded precisely by the Sidon condition. With two new columns and no core columns, distinctness excludes a dependence. With two new columns and one or two core columns, Lemma~\ref{lem:core-sums} identifies the forbidden sums as $(s,t)$ with $s\ne0$ and $t\in I_s$. If $s=0$, no such core sum exists. This proves both necessity and sufficiency. The parameter formula follows from the rank--nullity theorem.
\end{proof}

\begin{proposition}[Rank and translation]\label{prop:rank}
Suppose $Q\ne\varnothing$ and choose $q_0\in Q$. With all vectors in the following span regarded as elements of $V\oplus V$, one has
\begin{equation}\label{eq:rank-formula}
 \rk\mathcal H(F,Q)
 =1+\dim\operatorname{span}\bigl(B_F\cup\{q+q_0:q\in Q\}\bigr).
\end{equation}
In particular, if $B_F$ spans $V\oplus V$, then this rank is $2m+1$. A common translation $Q\mapsto Q+q_*$ gives a row-equivalent parity-check matrix and hence the same code, for corresponding column orders.
\end{proposition}
\begin{proof}
Add the column $(1,q_0)$ to each other new column. The resulting columns with leading coordinate zero span the space on the right-hand side of \eqref{eq:rank-formula}. The column $(1,q_0)$ supplies one independent dimension. For translation, the invertible linear transformation $(e,q)\mapsto(e,q+e q_*)$ fixes every core column and sends $(1,q)$ to $(1,q+q_*)$.
\end{proof}

Thus the number of rows alone does not establish the code dimension. The rank must either be proved from the construction or checked on the explicit matrix. Similarly, Theorem~\ref{thm:extension} gives a lower bound on distance and the equality at five requires an additional argument.

\section{Compatible affine fibers}\label{sec:compatible-fibers}

Assume now that $F$ is quadratic. Use the normals $n_s$ and constants $c_s$ defined in Section~\ref{subsec:quadratic-derivatives}. By \eqref{eq:avoidance-equation}, condition~\eqref{eq:derivative-avoidance} becomes
\begin{equation}\label{eq:cross-fiber-constraint}
 \langle n_{y+y'},z+z'\rangle=1+c_{y+y'}\qquad(y\ne y').
\end{equation}
Fix distinct labels $Y=\{y_0,\ldots,y_{K-1}\}$ and require each fiber to be nonempty. Proposition~\ref{prop:rank} allows a simultaneous normalization $y_0=0$ and $t_0=0$ for a chosen point $t_0$ of the zeroth fiber. The normalized label set represents an equivalent extension problem.

Choose tentative affine representatives $t_a\in V$. The compatibility system is
\begin{equation}\label{eq:basepoint-system}
 \langle n_{y_a+y_b},t_a+t_b\rangle=1+c_{y_a+y_b}
 \qquad(0\le a<b<K).
\end{equation}
For each $a$ define
\begin{equation}\label{eq:fiber-direction}
 V_a=\bigcap_{b\ne a}\Ker\langle n_{y_a+y_b},\cdot\rangle,
 \qquad
 d_a=\dim V_a=m-\rk\{n_{y_a+y_b}:b\ne a\}.
\end{equation}
When $K=1$, the empty intersection is $V$, so $d_0=m$. Equivalently, $V_a$ is the orthogonal complement of the span of the ortho-derivative values $\pi_F(y_a+y_b)$ for $b\ne a$. Thus the potential size of each fiber depends on the rank of the normals incident with its label, rather than merely on the number of labels. We call $t_a+V_a$ an \emph{admissible affine space} and $t_a$ an \emph{affine representative}. The fiber $Z_a$ will be a selected subset of this space.

\begin{theorem}[Affine-fiber characterization]\label{thm:affine-fibers}
For nonempty fibers $Z_a$, equation~\eqref{eq:cross-fiber-constraint} holds for every pair of points from distinct fibers if and only if there exist affine representatives $t_a\in Z_a$ satisfying \eqref{eq:basepoint-system} such that
\begin{equation}\label{eq:affine-fiber-containment}
 Z_a\subseteq t_a+V_a\qquad(0\le a<K).
\end{equation}
Conversely, any solution $(t_a)$ of \eqref{eq:basepoint-system} and any nonempty subsets $Z_a\subseteq t_a+V_a$, whether or not they contain the specified $t_a$, satisfy all cross-fiber derivative constraints.
\end{theorem}
\begin{proof}
Choose $t_a\in Z_a$. For $z\in Z_a$ and $b\ne a$, compare \eqref{eq:cross-fiber-constraint} for $(y_a,z),(y_b,t_b)$ with the same equation for $(y_a,t_a),(y_b,t_b)$. Adding the equations gives $\langle n_{y_a+y_b},z+t_a\rangle=0$. Taking all $b\ne a$ proves \eqref{eq:affine-fiber-containment}, and the affine representatives themselves satisfy \eqref{eq:basepoint-system}.

Conversely, write $z=t_a+u$, $z'=t_b+v$, with $u\in V_a$, $v\in V_b$. Both $\langle n_{y_a+y_b},u\rangle$ and $\langle n_{y_a+y_b},v\rangle$ vanish. Hence the desired equation reduces to the corresponding equation for $t_a,t_b$.
\end{proof}

\begin{lemma}[Removing the derivative constants]\label{lem:basepoint-shift}
Set $r_a=t_a+F(y_a)$. Then \eqref{eq:basepoint-system} is equivalent to
\begin{equation}\label{eq:constant-free-system}
 \langle n_{y_a+y_b},r_a+r_b\rangle=1
 \qquad(0\le a<b<K).
\end{equation}
\end{lemma}
\begin{proof}
For $s=y_a+y_b$, polarization gives $L_s(y_a)=F(y_b)+F(y_a)+F(s)$. Since $n_s$ annihilates $\im L_s$, we have $\langle n_s,F(y_a)+F(y_b)\rangle=c_s$. Substituting $t_a=r_a+F(y_a)$ in \eqref{eq:basepoint-system} therefore cancels $c_s$ and gives \eqref{eq:constant-free-system}.
\end{proof}

This is a change of variables in the compatibility system. It does not imply that $(y,z)\mapsto(y,z+F(y))$ is a linear row transformation. In particular, feasibility is determined by the derivative normals. Together with Theorem~\ref{thm:packing} below, the lemma shows that for fixed Sidon labels the maximum extension size is determined by these normals and their direction spaces, without separate dependence on the constants $c_s$.

\subsection{Computing the affine spaces}

For each $s\ne0$, evaluate $L_s$ on a basis of $V$. Solving the resulting homogeneous transpose system gives the unique nonzero normal $n_s$. The constant is $c_s=\langle n_s,F(s)\rangle$. The uniqueness uses the fact that the annihilator has dimension one over $\F$. These computations can be done once for a given $F$. The compatibility system may be solved in the constant-free form \eqref{eq:constant-free-system}, recovering $t_a=r_a+F(y_a)$.

With $t_0=0$, system~\eqref{eq:basepoint-system} has $m(K-1)$ binary unknowns and $\binom K2$ equations. Gaussian elimination either rejects $Y$ or expresses all solutions as one particular solution plus the kernel of its coefficient matrix. Independently, row reduction of the normals incident with label $a$ gives a basis of $V_a$ and all $2^{d_a}$ admissible points in its affine space.

There are useful equivalences among solutions. Replacing $t_a$ by $t_a+v_a$ with $v_a\in V_a$ preserves both the compatibility equations and the affine space $t_a+V_a$. A common translation of all affine representatives also preserves the equations and gives an equivalent code by Proposition~\ref{prop:rank}. Other solutions may give different affine spaces. The next section shows precisely when the attainable size is nevertheless independent of that choice.

\section{Sidon selection inside the fibers}\label{sec:fiber-selection}

Let $(t_a)$ solve \eqref{eq:basepoint-system}, choose nonempty $S_a\subseteq V_a$, and put
\[
 Z_a=t_a+S_a,\qquad
 Q=\bigcup_{a=0}^{K-1}\bigl(\{y_a\}\times Z_a\bigr).
\]
Define the pair-sum support
\begin{equation}\label{eq:delta}
 \Delta_a=\{u+v:u,v\in S_a,\ u\ne v\}\subseteq V_a\setminus\{0\}.
\end{equation}
Although sometimes called a difference set, this is a set of values, not a multiset. Its cardinality is $\binom{|S_a|}{2}$ exactly when $S_a$ is Sidon.

\begin{theorem}[Packing criterion for Sidon labels]\label{thm:packing}
Suppose the label set $Y$ is Sidon. Then $Q$ is Sidon if and only if
\begin{enumerate}
\item each $S_a$ is Sidon;
\item $\Delta_a\cap\Delta_b=\varnothing$ for $a\ne b$.
\end{enumerate}
Consequently, for fixed Sidon labels with a consistent compatibility system, the maximum possible $|Q|$ depends only on the subspaces $V_a$, and not on the chosen solution $(t_a)$.
\end{theorem}
\begin{proof}
The sum of two points from a common fiber has label-coordinate zero. Uniqueness of all such pair sums is equivalent to the two stated conditions.

The sum of points from distinct fibers $a,b$ has nonzero label coordinate $y_a+y_b$. Because $Y$ is Sidon, this determines the unordered fiber pair $\{a,b\}$. Consider two representations from that pair:
\[
 (t_a+u)+(t_b+v)=(t_a+u')+(t_b+v').
\]
If one of $u=u'$ or $v=v'$ holds, cancellation gives the other. Otherwise the equality is equivalent to $u+u'=v+v'\in\Delta_a\cap\Delta_b$. Thus the two conditions also guarantee uniqueness of every cross-fiber pair sum. Neither condition depends on the affine representatives, proving the final assertion.
\end{proof}

\begin{corollary}[Affine-fiber construction]\label{cor:construction}
Let $F$ be quadratic APN with $F(0)=0$. Choose distinct Sidon labels $Y\ne\varnothing$, a solution of \eqref{eq:basepoint-system}, and nonempty Sidon sets $S_a\subseteq V_a$ whose pair-sum supports are pairwise disjoint. Then the columns
\begin{equation}\label{eq:construction-columns}
 \{(0,x,F(x)):x\ne0\}\ \cup\
 \bigcup_a\{(1,y_a,t_a+u):u\in S_a\}
\end{equation}
define a binary linear code of length $2^m-1+\sum_a|S_a|$ and minimum distance at least five. Its dimension is this length minus the rank in \eqref{eq:rank-formula}.
\end{corollary}
\begin{proof}
Theorem~\ref{thm:affine-fibers} proves derivative avoidance, Theorem~\ref{thm:packing} proves that $Q$ is Sidon, and Theorem~\ref{thm:extension} applies.
\end{proof}

\subsection{Arbitrary label sets}\label{subsec:arbitrary-labels}

Requiring $Y$ to be Sidon is a search restriction and not a necessary condition for the construction. For $a<b$ put
\begin{equation}\label{eq:cross-sum-support}
 E_{ab}=t_a+t_b+S_a+S_b=Z_a+Z_b\subseteq V.
\end{equation}
Thus the set of pair sums from fibers $a$ and $b$ is
\[
 \{(y_a,z)+(y_b,z'):z\in Z_a,\ z'\in Z_b\}
 =\{y_a+y_b\}\times E_{ab}.
\]
Pair sums from different fiber pairs can therefore coincide only when their label sums agree, and in that case, disjointness of their supports $E_{ab}$ excludes such collisions.

\begin{proposition}[General fiber criterion]\label{prop:general-labels}
For arbitrary distinct labels $Y$, the set $Q$ is Sidon if and only if the two conditions of Theorem~\ref{thm:packing} hold and, in addition,
\begin{equation}\label{eq:cross-pair-disjointness}
 E_{ab}\cap E_{cd}=\varnothing
 \quad\text{whenever}\quad
 y_a+y_b=y_c+y_d\ne0,\quad \{a,b\}\ne\{c,d\}.
\end{equation}
Here $a<b$ and $c<d$. The latter condition may depend on the affine representatives.
\end{proposition}
\begin{proof}
Pair sums with label-coordinate zero give exactly the within-fiber conditions already proved. For a fixed nonzero label sum, sums within one fiber pair are unique precisely when its two pair-sum supports are disjoint, as in the proof of Theorem~\ref{thm:packing}. Sums from different fiber pairs are unique precisely when their supports $E_{ab}$ are disjoint. These possibilities exhaust all pair sums.
\end{proof}

Thus a search using arbitrary labels can still use the affine spaces of Theorem~\ref{thm:affine-fibers}, followed by a full Sidon search in $V\oplus V$. The additional cross-fiber conditions may distinguish different solutions of the compatibility system.

\subsection{Packing bounds}\label{subsec:packing-bounds}

Set $k_a=|S_a|$. For any subset $J$ of the fiber indices, disjointness and \eqref{eq:delta} give
\begin{equation}\label{eq:local-packing-bound}
 \sum_{a\in J}\binom{k_a}{2}
 \le \left|\bigcup_{a\in J}(V_a\setminus\{0\})\right|.
\end{equation}
In particular, $\sum_a\binom{k_a}{2}\le2^m-1$. If $M(d)$ is the largest Sidon size in $\F^d$, then
\begin{equation}\label{eq:fiber-size-bound}
 k_a\le M(d_a)\le
 \left\lfloor\frac{1+\sqrt{1+8(2^{d_a}-1)}}2\right\rfloor.
\end{equation}
The exact small-dimensional values used below are $M(3)=4$, $M(4)=6$, and $M(5)=7$ \cite[Table~2]{CzerwinskiPott2026}. The inequalities constrain size profiles; they do not ensure that a disjoint packing realizing a profile exists.

There is a further capacity bound that also holds for arbitrary labels. For each $s\ne0$, all cross-fiber sums with label sum $s$ must be distinct and lie outside $I_s$, a set of size $2^{m-1}$. Consequently,
\begin{equation}\label{eq:cross-capacity}
 \sum_{\substack{a<b\\y_a+y_b=s}} k_a k_b\le2^{m-1}.
\end{equation}
Bounds \eqref{eq:local-packing-bound}--\eqref{eq:cross-capacity} can reject impossible size profiles before searching for the individual points. They apply to nonempty occupied fibers. A search allowing empty fibers can instead work with their occupied subset of labels.

\section{Finite search and reproducibility}\label{sec:search}

We describe an exact construction procedure, not a reconstruction of the original discovery runs. The input functions and labels of the two examples are given explicitly in Section~\ref{sec:instances}, the supplement contains the complete input functions, selected fibers, and verification programs.

The structural results separate algebraic compatibility from combinatorial selection. For a fixed quadratic APN table:
\begin{enumerate}
\item Check that the table is normalized and quadratic APN. Precompute $(n_s,c_s)$ for all $s\ne0$.
\item Enumerate the label sets under consideration, specifying the number of labels and whether the labels are required to be Sidon. Normalize one label to zero by translation.
\item Solve \eqref{eq:basepoint-system}. Discard inconsistent systems, compute all $V_a$, and use the packing bounds to reject insufficient size profiles. The ranks in \eqref{eq:fiber-direction} provide a useful criterion for prioritizing compatible label sets: low ranks allow larger individual fibers, although the packing bounds must also be considered.
\item For Sidon labels, use any one solution of the compatibility system and search for the packing of Theorem~\ref{thm:packing}. For arbitrary labels, retain the additional conditions of Proposition~\ref{prop:general-labels} and enumerate compatible affine spaces to the extent required by the stated search scope.
\item Build the parity-check columns and verify them with a separate program using Section~\ref{sec:verification}. Store the complete construction record for every reported result.
\end{enumerate}
Theorems~\ref{thm:affine-fibers} and \ref{thm:packing} prove completeness of this procedure for fixed Sidon labels when the selection search is exhaustive. For arbitrary labels, completeness also requires all relevant choices of compatible affine spaces, modulo justified equivalences. We do not claim an exhaustive search over APN functions, labels, or fiber counts, or any result on computational speed.

The explicit coordinate representatives of the APN functions and the selected fibers suffice to reconstruct both codes. We do not give a reconstruction of how the input functions and labels were originally selected. In particular, their extended-affine (EA) or Carlet--Charpin--Zinoviev (CCZ) equivalence classes and switching histories are not established by the certificates. The reproducibility claim is therefore for the constructions and their stated properties, rather than for the discovery runs.

\subsection{An exact Sidon search}

For fixed affine spaces, let $R_0=\bigcup_a\{y_a\}\times(t_a+V_a)$. Maintain a selected Sidon set $P\subseteq R_0$ and remaining candidates $R\subseteq R_0\setminus P$, each of which can individually be added to $P$. If $w\in R$ is selected, every newly forbidden candidate has the form
\begin{equation}\label{eq:forbidden-triples}
 w+p+q,\qquad p,q\in P,\quad p\ne q,
\end{equation}
where $P$ denotes the set before adding $w$. Indeed, the only new four-point obstruction contains $w$ and two previously selected points; all obstructions using only points of $P$ were excluded earlier. This yields the update
\[
 R\leftarrow R\setminus
 \bigl(\{w\}\cup\{w+p+q:p,q\in P,\ p\ne q\}\bigr),
 \qquad P\leftarrow P\cup\{w\}.
\]
An include/exclude branch-and-bound search starts with $P=\varnothing$ and $R=R_0$. It explores both the branch selecting $w$ with this update and the branch deleting $w$ without selecting it. To optimize over extensions with exactly the prescribed occupied label set $Y$, require that each label occur in the final selected set. Reject a branch if for some $a$,
\[
 (P\cup R)\cap\bigl(\{y_a\}\times(t_a+V_a)\bigr)=\varnothing.
\]
Only selected sets containing a point with each label are eligible as incumbents. A branch may also be pruned if a valid upper bound on its final size does not exceed the largest eligible size already found. The elementary bound is $|P|+|R|$; the fiber capacities and packing bounds can strengthen it. If the occupied label set may vary, search separately over the permitted occupied subsets and recompute their compatibility systems and direction spaces.

A bitset representation of $R$ and a vector-to-index lookup implement these exclusions without rebuilding candidate lists at each recursive call. The correctness of the procedure follows from the obstruction above and does not depend on this representation.

\section{Two explicit code constructions}\label{sec:instances}

We now specify both codes completely by quadratic vector polynomials and short fiber lists. Binary vectors in the coefficient and fiber tables and in Appendix~\ref{app:numerical-data} are represented by their decimal encodings. Addition of binary vectors is bitwise XOR. Cardinalities, dimensions, indices, and arithmetic used to encode columns use ordinary integer arithmetic.

Table~\ref{tab:summary} summarizes the principal numerical results. The fixed-label bounds refer only to the displayed APN function and occupied labels in each case.

\begin{center}
\begin{minipage}{\linewidth}
\centering\small
\captionof{table}{Summary of the two constructions and their verified properties.}\label{tab:summary}
\begin{tabular}{@{}lll@{}}
\toprule
Property & $m=6$ & $m=8$\\
\midrule
Core length & $63$ & $255$\\
Occupied labels & $7$ & $5$\\
Direction-space dimensions & $3,3,3,3,3,3,3$ & $4,4,5,4,5$\\
Admissible candidate points & $56$ & $112$\\
Selected extension points & $22$ & $28$\\
Code parameters & $[85,72,5]_2$ & $[283,266,5]_2$\\
Sidon-set size (including zero) & $86$ & $284$\\
Covering radius & $3$ & $3$\\
Weight-five codewords & $4351$ & $151419$\\
Optimal parity extension & $[86,72,6]_2$ & $[284,266,6]_2$\\
Fixed-label maximum & $22$ & between $28$ and $30$\\
\bottomrule
\end{tabular}
\end{minipage}
\end{center}

\subsection{Coordinates and exact matrix specification}\label{subsec:encoding}

Identify $x=(x_0,\ldots,x_{m-1})\in\F^m$ with the integer $\sum_i x_i2^i$. Define a quadratic function by its vector-valued algebraic normal form
\begin{equation}\label{eq:explicit-anf}
 F_m(x)=\sum_{i=0}^{m-1}x_i\ell_i
        +\sum_{0\le i<j<m}x_ix_jQ_{ij},
 \qquad \ell_i,Q_{ij}\in\F^m.
\end{equation}
The vector sums and scalar multiplications in this formula are over $\F$, so in integer notation the nonzero terms are combined by XOR. The coefficient tables below give $\ell_i$ and, in increasing order of $j$, the row $Q_{i,i+1},\ldots,Q_{i,m-1}$. There is no constant term.

Encode each parity-check column as
\begin{equation}\label{eq:integer-encoding}
 \operatorname{enc}(e,y,z)=e\,2^{2m}+y\,2^m+z.
\end{equation}
Once $F_m$ and the selected fibers are given, the entire matrix is specified by the columns
\begin{align}
 h_x&=x\,2^m+F_m(x)\qquad(1\le x<2^m),\label{eq:encoded-core}\\
 h_{y,z}&=2^{2m}+y\,2^m+z\qquad(z\in Z_y).
 \label{eq:encoded-extension}
\end{align}
The first $2^m-1$ columns are ordered by increasing $x$; the remaining columns may be ordered by increasing $y$ and then increasing $z$. Both distance witnesses below use only core columns, so this last ordering does not affect their indices. The supplementary JSON certificates also preserve the column order of the supplied input matrices.

\subsection{A \texorpdfstring{$[85,72,5]_2$}{[85,72,5]} code}\label{subsec:instance85}

Take $m=6$ and define $F_6$ by \eqref{eq:explicit-anf} with the coefficients in Table~\ref{tab:coeff85}. This supplies an unambiguous coordinate representative of the APN core.

\begin{center}
\begin{minipage}{\linewidth}
\centering\small
\captionof{table}{Vector coefficients of $F_6$.}\label{tab:coeff85}
\begin{tabular}{@{}rrl@{}}
\toprule
$i$ & $\ell_i$ & $Q_{i,i+1},\ldots,Q_{i,m-1}$\\
\midrule
0 & 10 & $13,\,58,\,8,\,28,\,18$\\
1 & 20 & $9,\,24,\,36,\,8$\\
2 & 14 & $52,\,16,\,48$\\
3 & 30 & $41,\,51$\\
4 & 24 & $31$\\
5 & 26 & ---\\
\bottomrule
\end{tabular}
\end{minipage}
\end{center}

For each of the $63$ nonzero directions $s$, direct evaluation of $D_sF_6$ gives $32$ values, each with multiplicity two. Hence $F_6$ is APN. Its quadraticity and $F_6(0)=0$ are immediate from the formula. Choose the seven labels
\[
 Y_6=\{0,4,24,33,46,48,60\}
\]
and the fibers in Table~\ref{tab:selected85}.

\begin{center}
\begin{minipage}{\linewidth}
\centering\small
\captionof{table}{Selected fibers for the length-85 code.}\label{tab:selected85}
\begin{tabular}{@{}rlr@{}}
\toprule
$y$ & $Z_y$ & $|Z_y|$\\
\midrule
0 & $\{0,9,20,32\}$ & 4\\
4 & $\{1,11,17\}$ & 3\\
24 & $\{12,13,52\}$ & 3\\
33 & $\{0,3,5,62\}$ & 4\\
46 & $\{5,7,33\}$ & 3\\
48 & $\{1,15,16\}$ & 3\\
60 & $\{19,27\}$ & 2\\
\bottomrule
\end{tabular}
\end{minipage}
\end{center}

The $21$ pair sums of distinct labels are different, so $Y_6$ is Sidon. Table~\ref{tab:directions85} gives the full direction spaces defined by \eqref{eq:fiber-direction} and compatible offsets $t_y$. All seven direction spaces have dimension three: the six incident normals at each label span a space of dimension only three. Their affine translates thus contain $56$ candidate points in total. This illustrates the role of low-rank normal spans in allowing sizable fibers. Some selected fibers have a smaller affine hull than their admissible affine space. The construction only requires containment.

The derivative normals and constants for every label pair are given in Table~\ref{tab:normals85}. They verify the compatibility equations \eqref{eq:basepoint-system}, and every selected fiber lies in its stated translate. The within-fiber pair-sum supports, listed in Table~\ref{tab:delta85}, have sizes $6,3,3,6,3,3,1$ and are pairwise disjoint. Thus Corollary~\ref{cor:construction} applies to the $22$ selected extension points.

\begin{theorem}\label{thm:code85}
The matrix specified by \eqref{eq:encoded-core}--\eqref{eq:encoded-extension}, Table~\ref{tab:coeff85}, and Table~\ref{tab:selected85} is a parity-check matrix of a binary linear $[85,72,5]_2$ code.
\end{theorem}
\begin{proof}
The construction has $63+22=85$ columns and minimum distance at least five by the checks above and Corollary~\ref{cor:construction}. Binary elimination gives rank $12$ for the $63$ core columns. Since the extension is nonempty, Proposition~\ref{prop:rank} gives total rank $13$ and dimension $85-13=72$.

The core columns at positions $1,2,7,41,45$ (one-based) are $74,148,494,2663,2903$. They satisfy
\[
 74\mathbin\oplus148\mathbin\oplus494\mathbin\oplus2663
       \mathbin\oplus2903=0.
\]
Here $\oplus$ denotes bitwise XOR. This supplies a weight-five codeword, so the distance equals five. Independently, the full matrix has $3570$ distinct pair sums, none equal to a column, and all its columns are distinct and nonzero.
\end{proof}

\subsection{A \texorpdfstring{$[283,266,5]_2$}{[283,266,5]} code}\label{subsec:instance283}

Take $m=8$ and define $F_8$ by \eqref{eq:explicit-anf} with the coefficients in Table~\ref{tab:coeff283}.

\begin{center}
\begin{minipage}{\linewidth}
\centering\small
\captionof{table}{Vector coefficients of $F_8$.}\label{tab:coeff283}
\begin{tabular}{@{}rrl@{}}
\toprule
$i$ & $\ell_i$ & $Q_{i,i+1},\ldots,Q_{i,m-1}$\\
\midrule
0 & 152 & $162,\,227,\,168,\,29,\,85,\,34,\,98$\\
1 & 136 & $192,\,203,\,242,\,29,\,175,\,49$\\
2 & 56 & $84,\,25,\,16,\,160,\,142$\\
3 & 65 & $124,\,107,\,52,\,248$\\
4 & 217 & $116,\,127,\,192$\\
5 & 149 & $236,\,255$\\
6 & 189 & $89$\\
7 & 142 & ---\\
\bottomrule
\end{tabular}
\end{minipage}
\end{center}

For every one of the $255$ nonzero directions, $D_sF_8$ has $128$ values, each attained exactly twice. Thus $F_8$ is quadratic APN. Use the five labels
\[
 Y_8=\{0,45,114,139,167\}
\]
and select the fibers of Table~\ref{tab:selected283}.

\begin{center}
\begin{minipage}{\linewidth}
\centering\small
\captionof{table}{Selected fibers for the length-283 code.}\label{tab:selected283}
\begin{tabular}{@{}rlr@{}}
\toprule
$y$ & $Z_y$ & $|Z_y|$\\
\midrule
0 & $\{0,30,34,77,133,244\}$ & 6\\
45 & $\{32,33,58,100,168\}$ & 5\\
114 & $\{0,15,70,107,170,246\}$ & 6\\
139 & $\{114,169,192,210,229\}$ & 5\\
167 & $\{1,16,57,140,170,191\}$ & 6\\
\bottomrule
\end{tabular}
\end{minipage}
\end{center}

The ten pair sums of distinct labels are different. Hence $Y_8$ is Sidon. The offsets and direction spaces in Table~\ref{tab:directions283} satisfy \eqref{eq:basepoint-system} and \eqref{eq:fiber-direction}, as can be checked from Table~\ref{tab:normals283}. Their dimensions are $4,4,5,4,5$: at labels $114$ and $167$, the four incident normals span a space of dimension three. The resulting affine spaces give $16+16+32+16+32=112$ admissible candidates. The selected fibers affinely span their respective admissible affine spaces. As permitted by Theorem~\ref{thm:affine-fibers}, the affine representative $t_{139}=9$ is not a selected point.

Table~\ref{tab:delta283} lists the five pair-sum supports. They are pairwise disjoint and have sizes $15,10,15,10,15$, certifying the required Sidon packing for the $28$ extension points.

\begin{theorem}\label{thm:code283}
The matrix specified by \eqref{eq:encoded-core}--\eqref{eq:encoded-extension}, Table~\ref{tab:coeff283}, and Table~\ref{tab:selected283} is a parity-check matrix of a binary linear $[283,266,5]_2$ code.
\end{theorem}
\begin{proof}
Corollary~\ref{cor:construction} gives $255+28=283$ columns with minimum distance at least five. Elimination on the core gives rank $16$, so the full matrix has rank $17$ by Proposition~\ref{prop:rank}, and its kernel has dimension $266$. The core columns at one-based positions $1,2,6,50,55$ are $408,648,1648,12895,14143$, and
\[
 408\mathbin\oplus648\mathbin\oplus1648\mathbin\oplus12895
       \mathbin\oplus14143=0.
\]
Therefore the minimum distance equals five. The separate full-matrix test finds $39903$ distinct pair sums, none equal to a column, and confirms that all columns are distinct and nonzero.
\end{proof}

\subsection{Packing bounds for the specified labels}\label{subsec:example-bounds}

For the direction spaces in Tables~\ref{tab:directions85} and \ref{tab:directions283}, the unions of nonzero vectors have sizes $28$ and $82$, respectively. These replace the weaker global budgets $63$ and $255$ in \eqref{eq:local-packing-bound}. Enumerating the integer profiles $1\le k_a\le M(d_a)$ and imposing that inequality for every nonempty subset of fibers gives Table~\ref{tab:packing-bounds}.

\begin{center}
\begin{minipage}{\linewidth}
\centering\small
\captionof{table}{Bounds for the specified occupied labels and direction
spaces. The upper bounds optimize necessary size inequalities only.}
\label{tab:packing-bounds}
\begin{tabular}{@{}rrrrr@{}}
\toprule
$m$ & Fibers & Union size & Achieved $|Q|$ & Upper bound on $|Q|$\\
\midrule
$6$ & $7$ & $28$ & $22$ & $23$\\
$8$ & $5$ & $82$ & $28$ & $30$\\
\bottomrule
\end{tabular}
\end{minipage}
\end{center}

The supplementary check enumerates $4^7$ and $6^3 7^2$ profiles, respectively, using $M(3)=4$, $M(4)=6$, and $M(5)=7$. These bounds apply to the displayed labels and spaces, independently of the compatible affine representatives by Theorem~\ref{thm:packing}. They neither prove that the upper endpoints are attainable nor bound all APN extensions.

\begin{proposition}[Exact optimum for the seven length-85 labels]
\label{prop:fixed-label-optimum}
For the function $F_6$ and the seven occupied labels $Y_6$ in Section~\ref{subsec:instance85}, the maximum extension size is $22$. This maximum is independent of the solution of the compatibility system.
\end{proposition}
\begin{proof}
The direction spaces in Table~\ref{tab:directions85} all have dimension three. A nonempty Sidon subset $S_a\subseteq V_a$ can be translated within $V_a$ to contain zero without changing its pair-sum support $\Delta_a$. Its size is at most four by the elementary pair-count bound. Thus it suffices to enumerate
\[
 S_a=\{0\}\cup T,\qquad
 T\subseteq V_a\setminus\{0\},\qquad 0\le |T|\le3,
\]
retaining only Sidon sets. After identifying equal pair-sum supports, this gives $22$ possibilities in each of the seven spaces. Keeping one representative per support loses no size information, since $|\Delta_a|=\binom{|S_a|}{2}$ determines the positive integer $|S_a|$.

The supplied program \texttt{verify\_optimum85.py} exhaustively selects one support per fiber, requiring disjointness. At each node it discards supports meeting the used support union and bounds the final size by the current size plus the sum of the largest remaining sizes in the unassigned fibers. This upper bound is valid even if those remaining choices cannot coexist. The search excludes total size at least $23$ in $52{,}535$ nodes, counting the root and pruned calls. The supplement includes the verifier and its expected output. Theorem~\ref{thm:packing} makes this exclusion valid for every solution of the compatibility system. The selected fibers in Table~\ref{tab:selected85} attain size $22$, proving equality.
\end{proof}

This improves the size-inequality upper bound $23$ in Table~\ref{tab:packing-bounds} to an exact maximum of $22$ for the specified seven labels. For the five length-283 labels, the verified interval remains $28$ to $30$.

\subsection{Shortenings, parity extensions, and comparisons}\label{sec:comparisons}

Both weight-five witnesses involve only core columns, and both cores have full rank in $V\oplus V$. Consequently, deleting any selection of new columns while retaining at least one new column preserves both the full check rank and the exact distance five. Deleting parity-check columns corresponds to shortening the code in those positions. In particular, the two constructions provide
\[
 [n,n-13,5]_2\quad(64\le n\le85),\qquad
 [n,n-17,5]_2\quad(256\le n\le283).
\]
\begin{corollary}[Optimal distance-six extensions]\label{cor:distance-six}
There exist binary linear codes
\[
 [N,N-14,6]_2\quad(65\le N\le86),\qquad
 [N,N-18,6]_2\quad(257\le N\le284).
\]
All have the largest possible minimum distance for their length and dimension. In particular, if $d_{\max,2}(n,k)$ denotes the largest minimum distance of a binary linear $[n,k]$ code, then
\[
 d_{\max,2}(86,72)=6,\qquad d_{\max,2}(284,266)=6.
\]
\end{corollary}
\begin{proof}
Append to each codeword of each preceding shortening its overall parity. This injective linear map preserves dimension. Odd weights increase by one and even weights remain unchanged, so minimum distance five becomes at least six. The retained weight-five core witnesses become weight-six words, giving equality.

For optimality, a binary linear $[N,K]$ code of minimum distance at least seven would have disjoint Hamming balls of radius three, so the Hamming bound would require
\[
 \sum_{j=0}^{3}\binom Nj\le 2^{N-K}.
\]
At the smallest length in each family,
\[
 \sum_{j=0}^{3}\binom{65}{j}=45826>2^{14},\qquad
 \sum_{j=0}^{3}\binom{257}{j}=2829314>2^{18}.
\]
The sum increases with $N$, whereas the redundancy $N-K$ remains constant within each family. Thus minimum distance at least seven is impossible throughout both families, and the parity extensions attain six.
\end{proof}

Adjoining the zero vector to either full column set yields a Sidon set, of size $86$ in dimension $13$ and size $284$ in dimension $17$. Table~2 of \cite{CzerwinskiPott2026} lists Sidon size $82$ in dimension $13$, corresponding to code length $81$. For dimension $17$, taking the odd parameter $n=9$ in \cite[Theorem~5.6]{Thornburgh2025} gives a Sidon set of size
\[
 2^8+2\left\lfloor\frac{2^{11/2}+1}{4}\right\rfloor+1
 =256+22+1=279.
\]
This gives the dimension-$17$ reference point in Table~\ref{tab:comparison} and the stated increase of five points.

As a further benchmark, Grassl's online tables \cite{GrasslCodeTables} list $4\le d_{\max,2}(85,72)\le6$ and $5\le d_{\max,2}(86,72)\le6$ (entries consulted on 10 December 2026). The length-$85$ construction improves the displayed lower bound to five, and the parity extension raises the displayed lower bound for length $86$ to six, attaining the upper bound. These entries are not a comprehensive record of the recent literature, so we distinguish the improvement of the tabulated bounds from a claim of priority. For lengths $283$ and $284$, we restrict our comparisons to the cited construction and the Hamming-bound argument above, respectively.

\subsection{Covering radius and maximality under column addition}

\begin{proposition}\label{prop:covering}
Both displayed codes have covering radius three. Neither displayed parity-check matrix admits an additional column in its current check space while retaining minimum distance at least five.
\end{proposition}
\begin{proof}
For a full-rank parity-check matrix, the minimum weight of a vector with syndrome $s$ is the minimum number of distinct columns summing to $s$. Enumerating sums of zero, one, two, and three columns gives the following counts, classified by this minimum number:
\[
\begin{array}{c|rrrr|r}
 &0&1&2&3&\text{Total}\\\hline
n=85 &1&85&3570&4536&8192\\
n=283&1&283&39903&90885&131072
\end{array}
\]
The totals are $2^{13}$ and $2^{17}$, so every syndrome has a representative of weight at most three, and some require three. This proves the covering-radius assertion. Every candidate column is therefore zero or a sum of at most three distinct existing columns; appending it creates a dependence of weight at most four.
\end{proof}

Since the codes have minimum distance five and covering radius three, both are quasi-perfect double-error-correcting codes. Equivalently, the maximality assertion means that adjoining zero to either column set gives an inclusion-maximal Sidon set. This does not rule out larger sets obtained by replacing columns or changing the core or labels.

The same enumeration gives $4351$ and $151419$ weight-five codewords, respectively: count equalities between a pair sum and a disjoint triple sum, then divide by $\binom52=10$. The supplementary \texttt{extra\_checks.py} reproduces these counts, the syndrome counts, and the size bounds in Table~\ref{tab:packing-bounds}. The weight-five counts can also be computed from the dual weight distributions using the MacWilliams identity.

\section{Independent verification of a certificate}\label{sec:verification}

The existence claim can be checked without reproducing the search. Let $h_1,\ldots,h_n$ be the supplied integer columns, with $0\le h_i<2^r$, and let $A=\{h_1,\ldots,h_n\}$.

\begin{proposition}[Quadratic-time distance certificate]\label{prop:certificate}
The columns have no dependence of weight at most four if and only if
\begin{enumerate}
\item all $h_i$ are nonzero and pairwise distinct;
\item none of the pair sums $h_i+h_j$, $i<j$, belongs to $A$;
\item the $\binom n2$ pair sums are pairwise distinct.
\end{enumerate}
These tests take $O(n^2)$ integer XOR operations and $O(n^2)$ stored pair sums using a dictionary with expected constant-time operations. This counts operations on the column encodings, rather than bit operations for unbounded check-space dimension.
\end{proposition}
\begin{proof}
The first condition excludes weights one and two. The second excludes weight three: if $h_i+h_j=h_k$, distinctness and nonzeroness force three distinct indices. A weight-four dependence is an equality of two disjoint pair sums. Conversely, an equality of two different pair sums cannot have exactly one shared index, by cancellation and distinctness. It therefore supplies a weight-four dependence. This proves equivalence with the third condition.
\end{proof}

Binary Gaussian elimination computes the rank $\rho$ and establishes $k=n-\rho$. To prove that $d=5$, additionally supply five distinct indices $i_1,\ldots,i_5$ such that
\begin{equation}\label{eq:weight-five-witness}
 h_{i_1}+h_{i_2}+h_{i_3}+h_{i_4}+h_{i_5}=0.
\end{equation}
The indices must refer to actual columns of the supplied matrix.

\subsection{Verifying the construction data}

When a certificate contains the columns in \eqref{eq:integer-encoding}, its APN-fiber data can also be checked independently. First confirm that the leading-zero block consists of exactly one column for every nonzero $x$, recovering $F(x)$ from its low $m$ bits and setting $F(0)=0$. Group the leading-one columns by their middle $m$ bits to recover the fibers $Z_a$.

Check the APN property directly: for each $s\ne0$, count the values $F(x+s)+F(x)$ for all $x$ and require every nonzero multiplicity to be two. Check quadraticity independently by a Boolean M\"obius transform of the lookup table; all coefficients indexed by masks of weight greater than two must vanish. Then test derivative avoidance for all cross-fiber point pairs and test that $Q$ is Sidon. These checks do not depend on how the normals or affine representatives were computed. They distinguish a certificate of code existence from a certificate of the proposed construction. A different row basis can obscure the block form, so any transformation to the stated coordinates must be supplied if needed.

The supplement contains \texttt{certificates/code85.json} and \texttt{certificates/code283.json}, with the complete lookup tables, fibers, ordered integer columns, zero-based weight-five witnesses, and all coefficient and structural tables printed here. The standard-library Python program \texttt{verify\_codes.py} checks both code existence and the stated APN-fiber construction; \texttt{extra\_checks.py} reproduces the syndrome, weight and packing-bound computations reported in Section~\ref{sec:instances}; and \texttt{verify\_optimum85.py} certifies the support-packing exclusion in Proposition~\ref{prop:fixed-label-optimum} using the structural data validated by \texttt{verify\_codes.py}. These checks are independent of the discovery search. The supplement's \texttt{README.md} gives commands, coordinate and parsing conventions, and the scope of each check.

\section{Discussion}\label{sec:discussion}

The structural reduction separates the extension problem into compatibility and packing. For quadratic APN functions, the ortho-derivative determines the constant-free compatibility system and the direction subspaces. For Sidon labels the attainable extension size then depends only on these subspaces; for arbitrary labels, translated cross-fiber supports can impose additional restrictions. This distinction explains why the choice of affine representatives need not enter the packing search in the Sidon-label case. Equivalently, one can view the selection as a multiple-choice set-packing problem: for each direction space, choose one realizable Sidon pair-sum support, with weight equal to the size of its underlying nonempty Sidon set, so that the chosen supports are pairwise disjoint and their total weight is maximized.

The geometry of the ortho-derivative is a natural starting point for improving the construction. In particular, the seven labels of the length-$85$ example give only three independent normals incident with each label, despite imposing six cross-fiber constraints there. The length-$283$ example likewise benefits from two direction spaces of dimension five. Adding a label introduces further compatibility constraints and can decrease the dimensions of existing direction spaces. Thus a larger label set offers more fibers, but can reduce their individual capacities. Moreover, large individual capacities alone do not guarantee a good packing, since the nonzero parts of the direction spaces may overlap substantially.

Several questions follow. Which quadratic APN functions and label sets produce consistent compatibility systems with low-rank normal spans and favorable intersections of the direction spaces? Can those intersection patterns yield stronger packing bounds than the inequalities in Section~\ref{subsec:packing-bounds}? How much can arbitrary labels improve on the Sidon-label restriction? Finally, can one construct an explicit infinite family of compatible labels and selected fibers without a finite search? The present examples establish useful finite constructions and, for the seven length-$85$ labels, an exact fixed-label maximum. They do not establish maximal possible code length at either redundancy.

\appendix
\section{Affine-space, derivative, and packing data}\label{app:numerical-data}

The following tables give the affine representatives and direction-space bases, all derivative hyperplanes needed by the two extensions, and their within-fiber pair-sum supports. The pairing is $\langle n,z\rangle=\operatorname{parity}(n\mathbin\&z)$, where $\&$ is bitwise AND. In the derivative tables, $a,b$ denote the label vectors themselves (rather than the fiber indices used in the theorems). The row $(s,n_s,c_s)$ specifies
\[
 s=a\mathbin\oplus b,\qquad
 \im D_sF_m=\{z:\langle n_s,z\rangle=c_s\}.
\]
Every row is checked against the complete derivative image computed from \eqref{eq:explicit-anf}. The direction spaces are then obtained by intersecting the stated kernels, and the offsets, indexed here by label value, satisfy $\langle n_{a+b},t_a+t_b\rangle=1+c_{a+b}$.

\subsection{Length 85}

\begin{center}
\begin{minipage}{\linewidth}
\centering\small
\captionof{table}{Compatible affine spaces $t_y+V_y$ for length 85.}\label{tab:directions85}
\begin{tabular}{@{}rrrl@{}}
\toprule
$y$ & $t_y$ & $\dim V_y$ & Basis of $V_y$\\
\midrule
0 & 0 & 3 & $\{9,20,32\}$\\
4 & 1 & 3 & $\{10,16,36\}$\\
24 & 12 & 3 & $\{1,16,40\}$\\
33 & 0 & 3 & $\{3,5,56\}$\\
46 & 5 & 3 & $\{2,29,36\}$\\
48 & 1 & 3 & $\{5,11,17\}$\\
60 & 19 & 3 & $\{6,8,32\}$\\
\bottomrule
\end{tabular}
\end{minipage}
\end{center}

\begin{center}
\begin{minipage}{\linewidth}
\centering\small
\captionof{table}{Derivative hyperplanes for the length-85 extension.}\label{tab:normals85}
\begin{tabular}{@{}rrrrr@{}}
\toprule
$a$ & $b$ & $s$ & $n_s$ & $c_s$\\
\midrule
0 & 4 & 4 & 11 & 0\\
0 & 24 & 24 & 2 & 1\\
0 & 33 & 33 & 31 & 1\\
0 & 46 & 46 & 9 & 0\\
0 & 48 & 48 & 29 & 0\\
0 & 60 & 60 & 22 & 1\\
4 & 24 & 28 & 46 & 1\\
4 & 33 & 37 & 47 & 0\\
4 & 46 & 42 & 37 & 0\\
4 & 48 & 52 & 10 & 1\\
4 & 60 & 56 & 1 & 1\\
24 & 33 & 57 & 40 & 0\\
24 & 46 & 54 & 44 & 0\\
24 & 48 & 40 & 42 & 0\\
24 & 60 & 36 & 6 & 1\\
33 & 46 & 15 & 24 & 1\\
33 & 48 & 17 & 55 & 0\\
33 & 60 & 29 & 7 & 1\\
46 & 48 & 30 & 61 & 0\\
46 & 60 & 18 & 17 & 0\\
48 & 60 & 12 & 23 & 1\\
\bottomrule
\end{tabular}
\end{minipage}
\end{center}

\begin{center}
\begin{minipage}{\linewidth}
\centering\small
\captionof{table}{Pair-sum supports for the length-85 extension.}\label{tab:delta85}
\begin{tabular}{@{}rl@{}}
\toprule
$y$ & $\Delta_y$\\
\midrule
0 & $\{9,20,29,32,41,52\}$\\
4 & $\{10,16,26\}$\\
24 & $\{1,56,57\}$\\
33 & $\{3,5,6,59,61,62\}$\\
46 & $\{2,36,38\}$\\
48 & $\{14,17,31\}$\\
60 & $\{8\}$\\
\bottomrule
\end{tabular}
\end{minipage}
\end{center}

\subsection{Length 283}

\begin{center}
\begin{minipage}{\linewidth}
\centering\small
\captionof{table}{Compatible affine spaces $t_y+V_y$ for length 283.}\label{tab:directions283}
\begin{tabular}{@{}rrrl@{}}
\toprule
$y$ & $t_y$ & $\dim V_y$ & Basis of $V_y$\\
\midrule
0 & 0 & 4 & $\{30,34,77,133\}$\\
45 & 32 & 4 & $\{1,26,68,136\}$\\
114 & 0 & 5 & $\{15,21,34,70,135\}$\\
139 & 9 & 4 & $\{18,37,76,133\}$\\
167 & 1 & 5 & $\{4,11,17,34,130\}$\\
\bottomrule
\end{tabular}
\end{minipage}
\end{center}

\begin{center}
\begin{minipage}{\linewidth}
\centering\small
\captionof{table}{Derivative hyperplanes for the length-283 extension.}\label{tab:normals283}
\begin{tabular}{@{}rrrrr@{}}
\toprule
$a$ & $b$ & $s$ & $n_s$ & $c_s$\\
\midrule
0 & 45 & 45 & 50 & 0\\
0 & 114 & 114 & 153 & 1\\
0 & 139 & 139 & 190 & 0\\
0 & 167 & 167 & 243 & 0\\
45 & 114 & 95 & 220 & 1\\
45 & 139 & 166 & 18 & 1\\
45 & 167 & 138 & 170 & 0\\
114 & 139 & 249 & 69 & 0\\
114 & 167 & 213 & 234 & 1\\
139 & 167 & 44 & 179 & 1\\
\bottomrule
\end{tabular}
\end{minipage}
\end{center}

\begin{center}
\begin{minipage}{\linewidth}
\centering\small
\captionof{table}{Pair-sum supports for the length-283 extension.}\label{tab:delta283}
\begin{tabular}{@{}rl@{}}
\toprule
$y$ & $\Delta_y$\\
\midrule
0 & $\{30,34,60,77,83,111,113,133,155,167,185,200,214,234,244\}$\\
45 & $\{1,26,27,68,69,94,136,137,146,204\}$\\
114 & $\{15,45,70,73,92,100,107,157,165,170,176,193,236,246,249\}$\\
139 & $\{18,37,55,76,105,123,151,160,178,219\}$\\
167 & $\{17,21,38,41,51,56,134,141,147,156,171,175,181,186,190\}$\\
\bottomrule
\end{tabular}
\end{minipage}
\end{center}

\end{document}